\documentclass[11pt,letterpaper]{article}
\usepackage[margin=0.85in]{geometry}
\usepackage{amsmath,amssymb,bm,booktabs}
\usepackage{graphicx,placeins}
\graphicspath{{./}{results_01/}{results_02/}{results_03/}{results_04/}{results_05/}{results_06/}{results_07/}}
\usepackage[hidelinks]{hyperref}
\newcommand{\Tr}{\operatorname{Tr}}
\newcommand{\sgn}{\operatorname{sgn}}
\newcommand{\BZ}{\mathrm{BZ}}
\newcommand{\I}{\mathbb{1}}
\newcommand{\doi}[1]{\href{https://doi.org/#1}{doi:#1}}
\title{Influence of Spatially Correlated Disorder on Topological Phase Transitions and Edge-State Transport in Two-Dimensional Chern Insulators}
\author{Zoran Milosavljevic\\\small Independent Researcher, Johns Hopkins University}
\date{}
\begin{document}
\maketitle
\begin{abstract}
We investigate Gaussian-correlated scalar disorder in the two-dimensional Qi--Wu--Zhang (QWZ) Chern insulator using spectral, topological, and transport calculations. Clean-limit benchmarks reproduce analytical band gaps, Chern numbers, and ribbon edge modes. A validated Gaussian field generator preserves the ensemble variance, although the uniform potential component accounts for substantial disorder power on small periodic lattices. A survey of 2304 disordered Hamiltonians on $L=12,16$ tori finds that increasing correlation length suppresses disorder-induced nontrivial Bott indices near an initially trivial mass and can favor their retention near an initially topological mass. Transport and bond-current calculations on the same 6144 disordered open devices distinguish enhanced transmission from boundary confinement. In a $40\times20$ device, increasing $\xi/a$ from zero to four reduces mean dimensionless conductance from $0.704$ to $0.234$ at $m/t=-2.2$, $W/t=1$, but increases it from $0.323$ to $0.594$ at $m/t=-1$, $W/t=2$. In the latter case, the conditional boundary concentration of absolute longitudinal current changes only from $0.208$ to $0.228$, near the uniform-profile reference $0.2$. These finite-device results distinguish correlation-enhanced transmission from restoration of clean edge confinement, without establishing a thermodynamic phase boundary or mobility gap.
\end{abstract}

\section{Introduction}
The quantized Hall response of a two-dimensional band insulator is related to the Chern number of its occupied states \cite{tknn}. Haldane demonstrated that this response can occur without net magnetic flux through the unit cell \cite{haldane}; related two-band models illustrate bulk-edge correspondence \cite{qwz,bulkedge}. Disorder breaks translational invariance and may destroy topology or induce nontrivial topology in a clean-trivial system, as in the topological Anderson insulator (TAI) \cite{li,grothtai}.

Disorder statistics matter beyond the amplitude: spatial correlations redistribute momentum transfer and can alter the conditions for localization and topology. Previous studies of quantum spin Hall systems found that correlations can suppress the TAI phase \cite{girschik}. Here we investigate a single chiral QWZ block at fixed ensemble RMS disorder. We compare an initially trivial and an initially topological reference mass, testing whether correlations affect disorder-induced topology and topological retention differently, and whether enhanced transmission corresponds to spatially confined boundary current. Clean spectral, topological and ribbon benchmarks (Simulations 1--3) and disorder validation (Simulation 4) establish the numerical framework for the finite-size Bott, transport and current surveys (Simulations 5--7). We focus on finite samples; thermodynamic phase classification and a broader originality assessment remain necessary.

\section{Model and numerical methods}
\subsection{Clean Hamiltonian and topology}
The noninteracting square-lattice QWZ Hamiltonian has two orbitals per site, lattice spacing $a$ and hopping scale $t>0$:
\begin{align}
 H_0(\bm k)&=\bm d(\bm k)\cdot\bm\sigma,\label{eq:bloch}\\
 \bm d(\bm k)&=\big(t\sin k_xa,\ t\sin k_ya,\ m+t[\cos k_xa+\cos k_ya]\big).
\end{align}
Here $\bm\sigma$ denotes orbital Pauli matrices. The energies are $E_\pm=\pm|\bm d|$. At half filling,
\begin{equation}
 \Delta=2\min_{\bm k\in\BZ}|\bm d|
 =2\min\{|m+2t|,|m|,|m-2t|\}.
 \label{eq:gap}
\end{equation}
Indeed, $|\bm d|^2/t^2$ is bilinear in $\cos(k_xa)$ and $\cos(k_ya)$, so its minimum occurs at a corner of their allowed square. With the Fourier convention $\psi(\bm r)=e^{i\bm k\cdot\bm r}u$, the real-space Hamiltonian is
\begin{align}
 H_0&=\sum_{\bm r}c_{\bm r}^\dagger m\sigma_z c_{\bm r}
 +\sum_{\bm r,\mu=x,y}\big[c_{\bm r}^\dagger T_\mu c_{\bm r+a\hat\mu}+\mathrm{H.c.}\big],\label{eq:real}\\
 T_\mu&=\frac{t}{2}(\sigma_z-i\sigma_\mu).
\end{align}
The occupied-band Berry connection is $\bm A=i\langle u_-|\nabla_{\bm k}u_-\rangle$. With $\hat{\bm d}=\bm d/|\bm d|$, its curvature and Chern number are
\begin{align}
 \Omega_-(\bm k)&=\tfrac12\hat{\bm d}\cdot(\partial_{k_x}\hat{\bm d}\times\partial_{k_y}\hat{\bm d}),\\
 C_-&=\frac{1}{2\pi}\int_{\BZ}\Omega_-(\bm k)\,d^2k.\label{eq:chern}
\end{align}
The four Dirac points have masses $m+2t,m,m,m-2t$ and chiralities $+1,-1,-1,+1$, giving
\begin{equation}
 C_-=\frac{\sgn(m+2t)-2\sgn(m)+\sgn(m-2t)}{2}
 =\begin{cases}
 +1,&-2<m/t<0,\\
 -1,&0<m/t<2,\\
 0,&|m/t|>2.
 \end{cases}
 \label{eq:classification}
\end{equation}
The invariant is undefined at $m/t=-2,0,2$. We use this orientation throughout.

\subsection{Gaussian-correlated scalar disorder}
An orbital-independent random potential modifies Eq.~\eqref{eq:real}:
\begin{align}
 H&=H_0+\sum_{\bm r} V(\bm r)c_{\bm r}^\dagger\I c_{\bm r},\label{eq:disorder}\\
 \langle V(\bm r)\rangle&=0,\qquad
 \langle V(\bm r)V(\bm r')\rangle=W^2e^{-|\bm r-\bm r'|^2/(2\xi^2)}.
 \label{eq:cov}
\end{align}
$W$ is the ensemble RMS energy, not the full width of a uniform distribution; $\xi=0$ denotes independent Gaussian site energies. In the continuum, $S(\bm q)=2\pi W^2\xi^2e^{-|\bm q|^2\xi^2/2}$, illustrating the shift toward smaller momentum transfer at larger $\xi$. The lattice implementation uses the discrete covariance.

On an $L\times L$ torus we use $K(n_x,n_y)=c_L(n_x)c_L(n_y)$, where
\begin{equation}
 c_L(n)=\frac{\sum_{p\in\mathbb Z}e^{-(n+pL)^2/[2(\xi/a)^2]}}
 {\sum_{p\in\mathbb Z}e^{-(pL)^2/[2(\xi/a)^2]}}.
\end{equation}
For white noise $K$ is the periodic Kronecker delta. Independent standard Gaussian inputs $z$ are filtered as
\begin{equation}
 V=W\mathcal F^{-1}[\sqrt{\mathcal F[K]}\,\mathcal F[z]],
 \label{eq:filter}
\end{equation}
using an unnormalized forward discrete Fourier transform and normalized inverse. Image sums, spectral positivity, inversion symmetry and covariance reconstruction are checked; only roundoff-level negative spectral values are clipped. No sample-specific centering or variance normalization is imposed.

For open strips we instead use $V=W A_xZA_y^{\mathsf T}$, with $Z$ an independent standard Gaussian matrix and $A_d$ the symmetric positive-semidefinite square root of $(K_d)_{ij}=e^{-(i-j)^2/[2(\xi/a)^2]}$ for $d=x,y$ (identity at $\xi=0$). This produces the nonperiodic covariance in Eq.~\eqref{eq:cov}.

\subsection{Finite-size topology}
Dense Hermitian diagonalization at half filling yields an occupied subspace $Q$ of the lowest $N=L^2$ eigenstates and the half-filling level separation $\delta=E_{N+1}-E_N$. The polar unitary factors $U_x,U_y$ of $Q^\dagger e^{2\pi iX/(La)}Q$ and $Q^\dagger e^{2\pi iY/(La)}Q$ are obtained by singular value decomposition. In the orientation of Eq.~\eqref{eq:classification}, the Bott index is \cite{loring}
\begin{equation}
 B=\frac{1}{2\pi}\operatorname{Im}\Tr\log(U_yU_xU_y^\dagger U_x^\dagger).
 \label{eq:bott}
\end{equation}
We sum principal commutator eigenphases before rounding and retain the residuals and conditioning diagnostics. A finite-size integer does not alone identify a thermodynamic phase.

\subsection{Two-terminal transport and spatial currents}
\label{sec:transport_method}
The central region has open transverse boundaries and is attached to clean semi-infinite QWZ leads of matching width, mass $m/t=-1$ and the same hopping. All transport calculations use $E_F/t=0.1$, with no spin degeneracy. Let $h_j$ denote the Hamiltonian of longitudinal slice $j$, $T=\I_{N_y}\otimes T_x$, and $z=E_F+i\eta$. Iterative layer doubling \cite{sancho} gives the lead surface Green functions $g^s_{L,R}$ and
\begin{equation}
 \Sigma_L=T^\dagger g_L^sT,\qquad
 \Sigma_R=Tg_R^sT^\dagger,\qquad
 \Gamma_{L,R}=i(\Sigma_{L,R}-\Sigma_{L,R}^\dagger).
\end{equation}
The right surface satisfies $g_R^s=[z\I-h_{\rm lead}-Tg_R^sT^\dagger]^{-1}$, with $T$ and $T^\dagger$ exchanged on the left. In the contacted Green function $G^r=[z\I-H-\Sigma_L-\Sigma_R]^{-1}$ the self-energies act on the end slices. The recursive embedding is
\begin{align}
 D_1&=[z\I-h_1-\Sigma_L]^{-1},\\
 D_j&=[z\I-h_j-T^\dagger D_{j-1}T-\delta_{j,N_x}\Sigma_R]^{-1},\\
 G^r_{j1}&=D_jT^\dagger G^r_{j-1,1}\quad(j>1), \qquad G^r_{11}\big|_{\rm first\ slice}=D_1.
\end{align}
The Landauer conductance is evaluated via the Green-function transmission formula \cite{fisherlee}:
\begin{equation}
 g\equiv\frac{G}{e^2/h}=\Tr[\Gamma_RG^r_{N_x1}\Gamma_L(G^r_{N_x1})^\dagger].
 \label{eq:transmission}
\end{equation}
The clean leads supply one propagating channel per direction at the chosen energy, so the lossless transmission is bounded by one. This does not establish the central sample's bulk topology.

To resolve injected current, define $X=G^rP_L\Gamma_L^{1/2}$, where $P_L$ embeds the input slice. The square root is positive semidefinite. Schur elimination uses $b_1=\Gamma_L^{1/2}$, $b_j=T^\dagger D_{j-1}b_{j-1}$; back-substitution gives $X_{N_x}=D_{N_x}b_{N_x}$ and $X_j=D_j(b_j+TX_{j+1})$. In units $t=\hbar=1$, the directed spectral-injection bond flux and site density are \cite{kwant}
\begin{align}
 J_{i\to j}&=-2\operatorname{Im}\Tr[X_i^\dagger H_{ij}X_j],&
 \rho_i&=\Tr(X_i^\dagger X_i).\label{eq:bond_current}
\end{align}
Here $X_i$ contains the two orbital rows at site $i$. These are left-injected spectral currents at one energy, not voltage-normalized absolute electric currents. At uncontacted sites and longitudinal bond cuts $x$,
\begin{align}
 \sum_{j\ \text{adjacent to }i}J_{i\to j}+2\eta\rho_i&=0,\label{eq:local_cont}\\
 \sum_y J_x(x,y)&=g+2\eta\sum_{x'>x,y}\rho_{x',y}.\label{eq:cut_identity}
\end{align}
The second equation accounts for downstream regulator absorption; $g=\Tr(X_{N_x}^\dagger\Gamma_RX_{N_x})$.

For zero-based lattice coordinates, central bond cuts are $\mathcal C=\{q,\ldots,N_x-2-q\}$ with $q=\lfloor N_x/4\rfloor$. Define
\begin{align}
 p_y&=\frac{\sum_{x\in\mathcal C}|J_x(x,y)|}{\sum_{x\in\mathcal C,y'}|J_x(x,y')|},\label{eq:profile}\\
 f_{e,k}&=\sum_{y=0}^{k-1}p_y+\sum_{y=N_y-k}^{N_y-1}p_y.\label{eq:edge_concentration}
\end{align}
We use $k=2$ (also record $k=1,3$) with uniform-profile reference $2k/N_y$. The absolute value retains counterflow: $f_{e,k}$ is not the fraction of net transmitted charge carried by edge channels. Backflow is the ratio of summed $\max(-J_x,0)$ to summed $|J_x|$ on central cuts. Mean profiles and concentrations are unweighted and conditional on $g\geq0.1$ to avoid interpreting predominantly reflected injection as through transport; disordered points with fewer than five qualifying samples are omitted. Comparisons also use jointly qualifying pairs.

\section{Results}
\subsection{Clean electronic spectrum (Simulation 1)}
\begin{figure}[!htbp]
\centering
\includegraphics[width=0.83\textwidth]{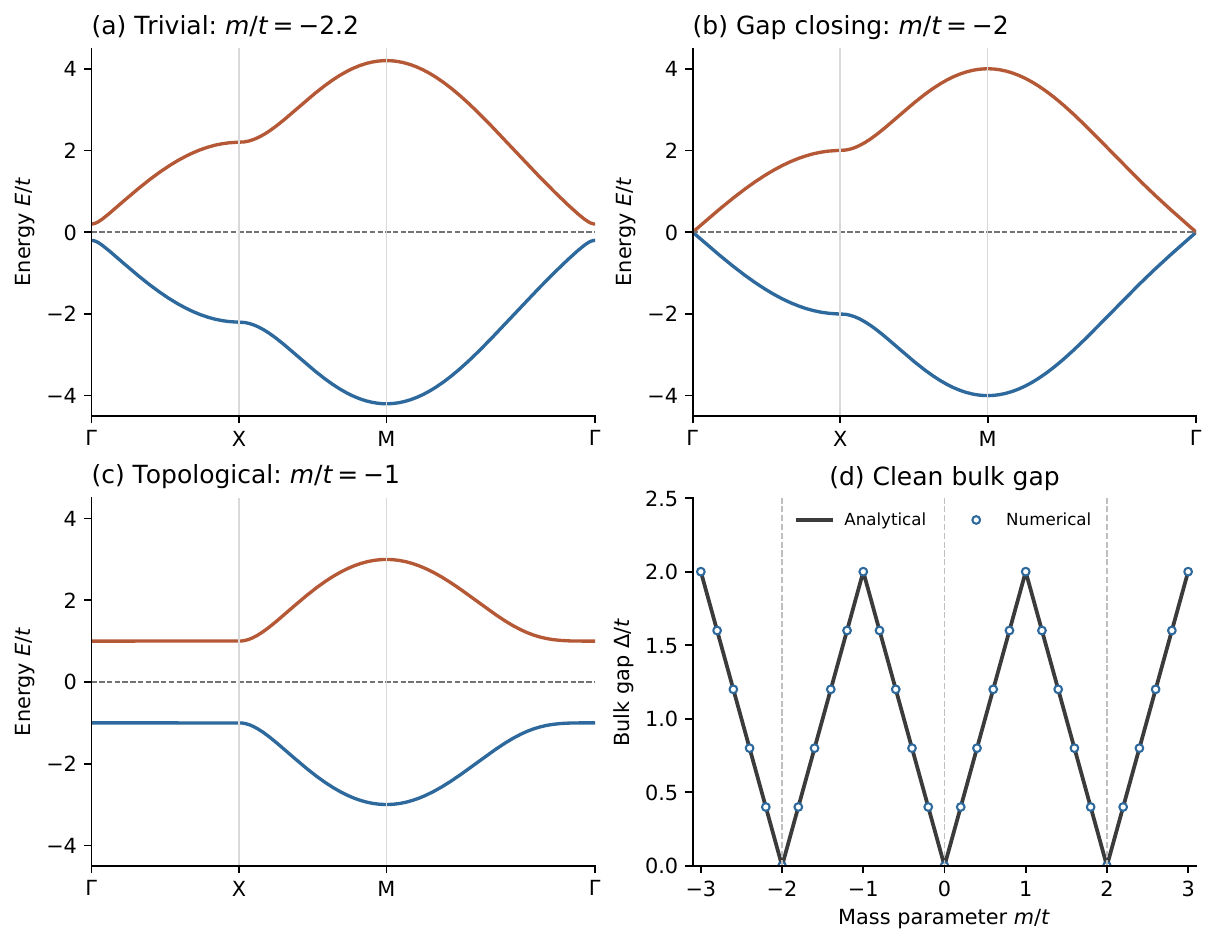}
\caption{Clean bands along $\Gamma$--$X$--$M$--$\Gamma$ for (a) $m/t=-2.2$, (b) $m/t=-2$, and (c) $m/t=-1$. (d) Numerical bulk gap (markers) and analytical result (line); vertical dashed lines mark gap closings.}
\label{fig:clean_bands}
\end{figure}

The Bloch Hamiltonian is diagonalized on a $101\times101$ momentum grid containing the high-symmetry points. The gap sweep covers $-3\leq m/t\leq3$ in steps of $0.05$. Figure~\ref{fig:clean_bands} confirms Eq.~\eqref{eq:gap}: the gap closes at $m/t=-2,0,2$, with maximum numerical residual $1.26\times10^{-15}t$. The reference masses $m/t=-2.2$ and $-1$ have gaps $0.4t$ and $2t$. This checks the spectrum at the exact minimizing momenta, not general mesh convergence.

\FloatBarrier
\subsection{Berry curvature and Chern number (Simulation 2)}
\begin{figure}[!htbp]
\centering
\includegraphics[width=0.82\textwidth]{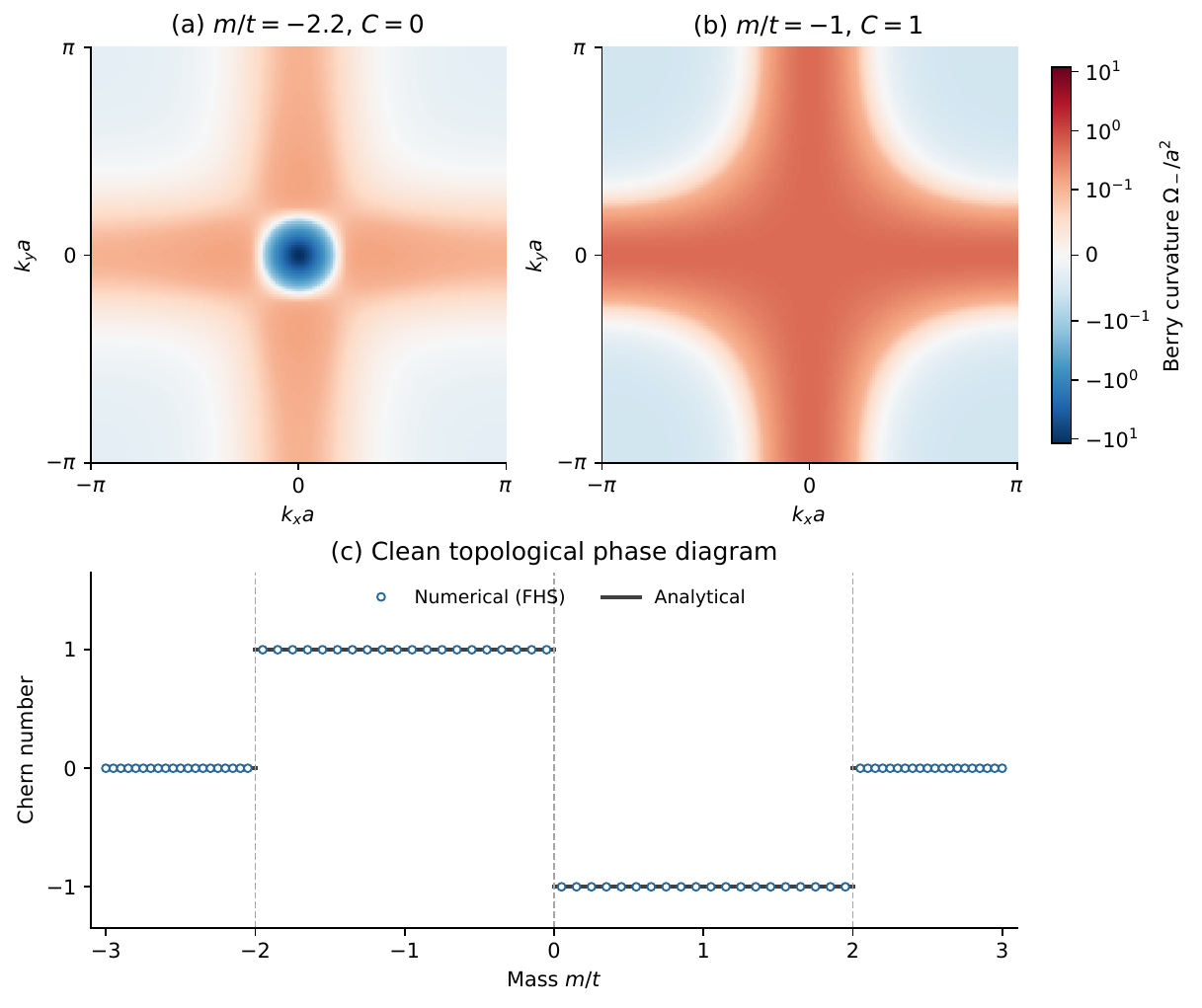}
\caption{Lower-band Berry curvature at (a) $m/t=-2.2$ and (b) $m/t=-1$ on $160\times160$ meshes (shared symmetric logarithmic color scale). (c) FHS Chern numbers for 80 gapped masses on an $80\times80$ mesh and analytical phases.}
\label{fig:berry_chern}
\end{figure}

On a periodic dimensionless momentum mesh $\bm q=a\bm k$ of spacing $\Delta q=2\pi/N_k$, the Fukui--Hatsugai--Suzuki method uses normalized lower-band overlaps \cite{fukui}:
\begin{align}
 U_\mu(\bm q)&=\frac{\langle u_-(\bm q)|u_-(\bm q+\Delta q\hat\mu)\rangle}
 {|\langle u_-(\bm q)|u_-(\bm q+\Delta q\hat\mu)\rangle|},\\
 \mathcal P(\bm q)&=U_x(\bm q)U_y(\bm q+\Delta q\hat x)U_x^*(\bm q+\Delta q\hat y)U_y^*(\bm q),\\
 \Phi(\bm q)&=-\arg\mathcal P(\bm q),\qquad
 C_{\rm FHS}=\frac{1}{2\pi}\sum_{\bm q}\Phi(\bm q),\qquad
 \Omega_-/a^2\simeq\frac{\Phi}{(\Delta q)^2}.
\end{align}
Critical masses are excluded. At $m/t=-3,-2.2,-1,1,3$, all four meshes $N_k=20,40,80,160$ reproduce $C=0,0,+1,-1,0$, respectively. The 80-mass sweep at $N_k=80$ also reproduces Eq.~\eqref{eq:classification} (Fig.~\ref{fig:berry_chern}); its minimum link overlap and logarithm branch margin are approximately $0.870$ and $2.72$ rad. Negative curvature near $\Gamma$ cancels positive contributions at the trivial mass, whereas the topological mass gives net flux $2\pi$.

An independent midpoint integration of the analytic curvature,
\begin{equation}
 \frac{\Omega_-}{a^2}=\frac{\cos q_x+\cos q_y+(m/t)\cos q_x\cos q_y}
 {2[\sin^2q_x+\sin^2q_y+(m/t+\cos q_x+\cos q_y)^2]^{3/2}},
\end{equation}
gives absolute Chern-integral errors $3.62\times10^{-2}$, $1.18\times10^{-3}$, $8.44\times10^{-7}$ and $3.93\times10^{-13}$ at $m/t=-2.2$ for the four meshes. Thus integer FHS results on coarse meshes need not imply convergence of the curvature integral near a gap closing.

\FloatBarrier
\subsection{Clean ribbon edge states (Simulation 3)}
\begin{figure}[!htbp]
\centering
\includegraphics[width=0.84\textwidth]{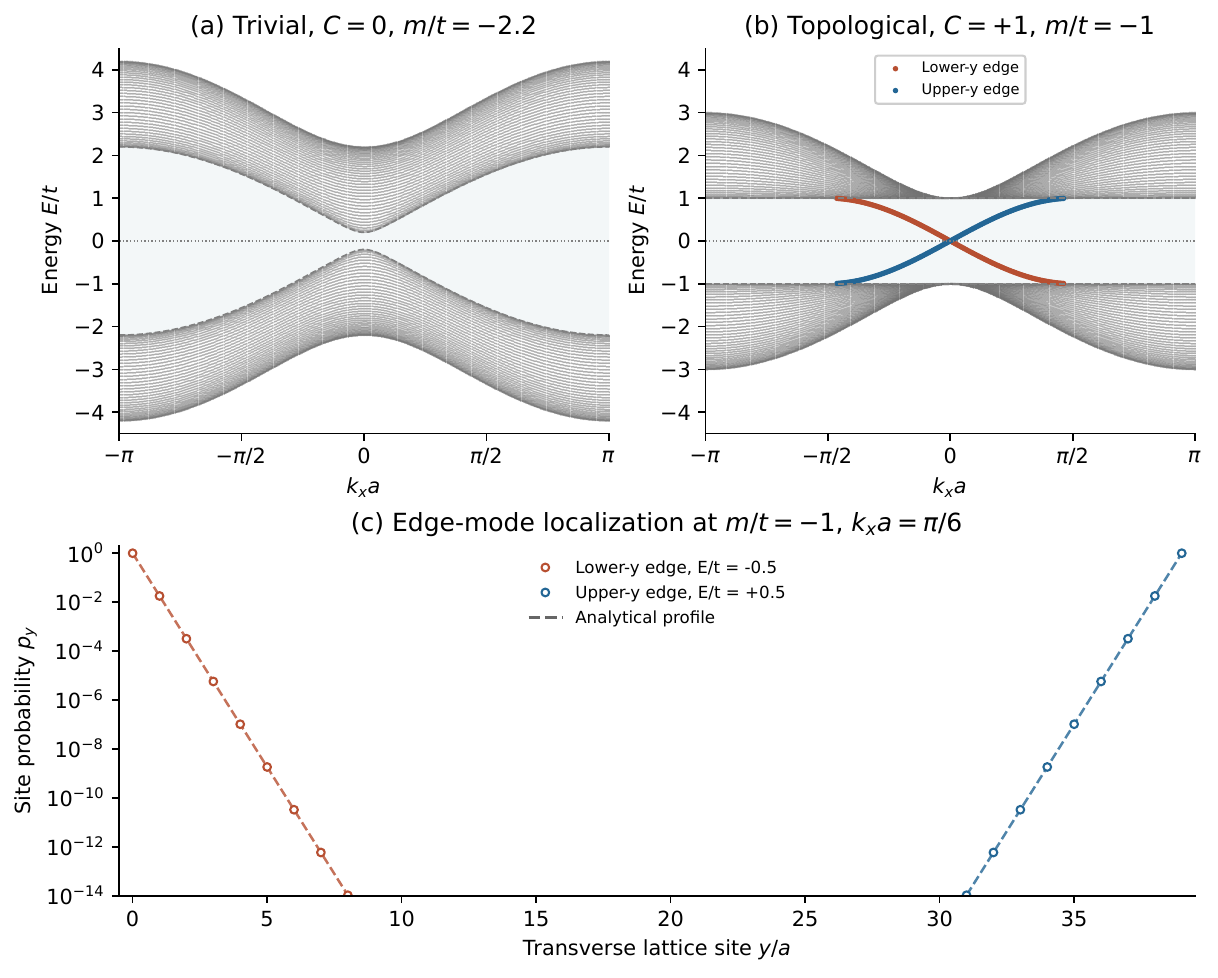}
\caption{Clean ribbon spectra ($L_y=40$): (a) trivial and (b) topological masses. Colored branches denote in-gap states localized on opposite edges. (c) Numerical and analytical edge probabilities at $k_xa=\pi/6$; values below $10^{-14}$ are omitted.}
\label{fig:edge_states}
\end{figure}

For a ribbon periodic along $x$, open along $y$, the transverse blocks at $q=k_xa$ are
\begin{align}
 H_{jj}/t&=\sin q\,\sigma_x+(m/t+\cos q)\sigma_z,\qquad
 H_{j,j+1}/t=\tfrac12(\sigma_z-i\sigma_y).
\end{align}
At 321 longitudinal momenta and width $L_y=40$, eigenstates with $|E|<E_{\rm bulk,min}(q)-10^{-8}t$ and more than half their probability in the combined outer three rows on each side are classified as boundary-localized. The difference in the two boundary probabilities must be at least $0.2$ to assign the side; $E_{\rm bulk,min}/t=[\sin^2q+(|m/t+\cos q|-1)^2]^{1/2}$.
Figure~\ref{fig:edge_states} shows no such in-gap modes at $m/t=-2.2$, while opposite-edge chiral branches traverse the gap at $m/t=-1$. This agrees with bulk-edge correspondence \cite{bulkedge}. In the semi-infinite ribbon,
\begin{equation}
 \lambda=-(m/t+\cos q),\qquad E_{\rm lower,upper}/t=\mp\sin q,\quad |\lambda|<1.
\end{equation}
At $m/t=-1$, $q=\pi/6$, $|\lambda|=0.1339746$ and $E/t=\mp0.5$. The probability profile measured inward from its edge is $p_j=(1-|\lambda|^2)|\lambda|^{2j}$, normalized on the finite ribbon by dividing by $1-|\lambda|^{2L_y}$. The numerical energies and profiles agree with this reference: at $L_y=20,40,60$ the outermost-site probability is $0.982051$ and the amplitude decay length is $\ell/a=-1/\ln|\lambda|=0.497486$. The first three sites contain $99.9994\%$ of the probability. This comparison is at one momentum well inside the gap, not a convergence test near the bulk continuum.

\FloatBarrier
\subsection{Correlated-disorder validation (Simulation 4)}
\begin{figure}[!htbp]
\centering
\includegraphics[width=0.86\textwidth]{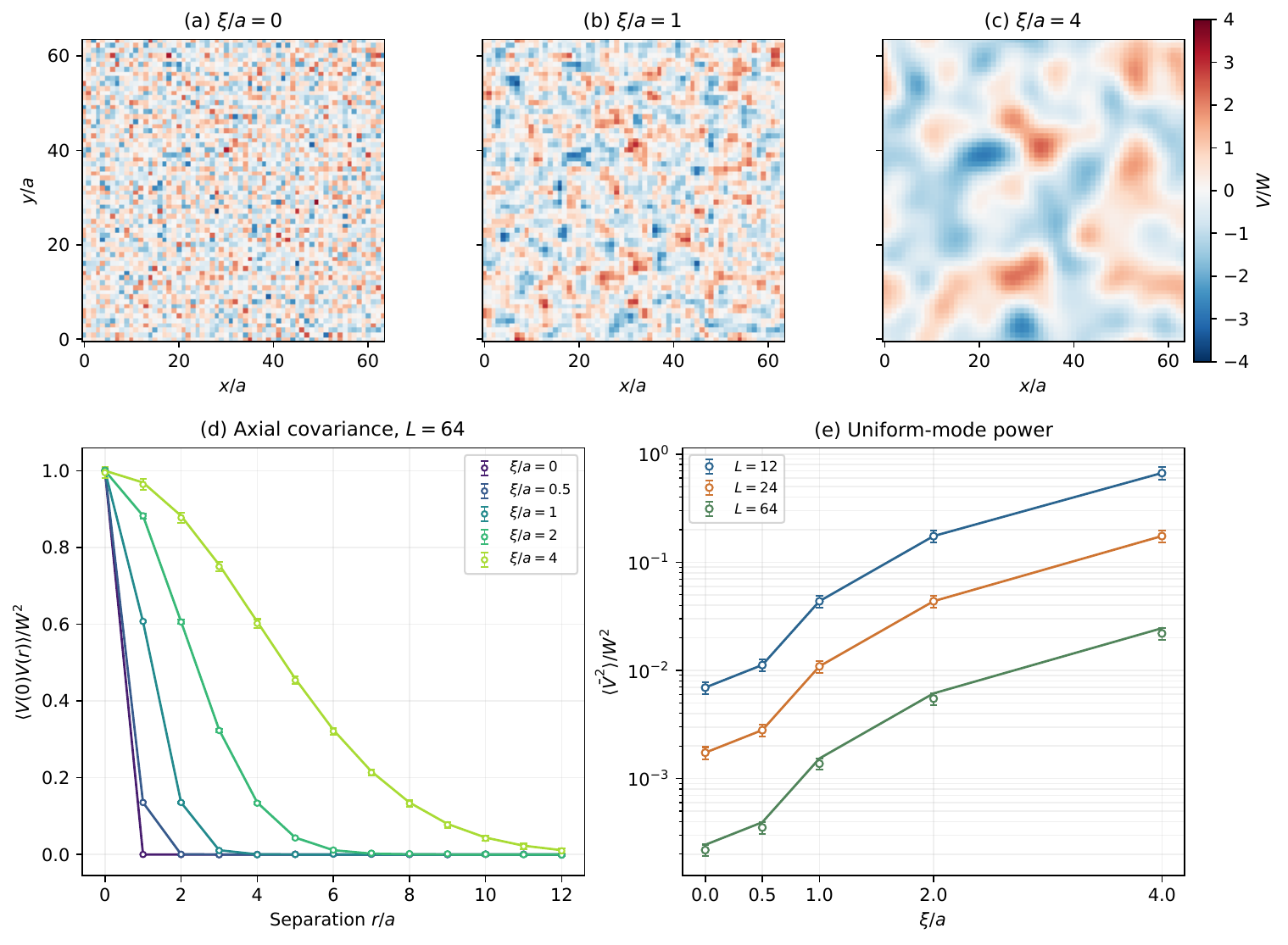}
\caption{(a)--(c) Matched $64\times64$ potentials at $\xi/a=0,1,4$. (d) Axial covariance and (e) uniform-mode power measured over 512 realizations (markers, two standard errors) versus exact finite-lattice expectations (lines).}
\label{fig:correlated_disorder}
\end{figure}

At $W/t=1$, we generate 512 independent white-noise arrays per size $L=12,24,64$, with base seed 20261222 and $L$ entering the seed sequence. Each is reused across $\xi/a=0,0.5,1,2,4$ (7680 filtered fields from 1536 independent inputs). The generator reproduces white noise at $\xi=0$ and scales linearly with $W$. The axial covariance estimator is
\begin{equation}
 \widehat K_L(d)=\frac{1}{2RL^2W^2}\sum_{j=1}^R\sum_{\bm n}V_j(\bm n)
 [V_j(\bm n+d\hat x)+V_j(\bm n+d\hat y)],
 \qquad R=512.
\end{equation}
Its expectation is $c_L(d)$; uncertainties use realization-level standard errors rather than treating correlated sites as independent. The mean squares agree with unity within two standard errors (Table~\ref{tab:disorder_validation}, Fig.~\ref{fig:correlated_disorder}). The maximum absolute standardized residual over tested means, moments and power statistics is 2.72 (descriptive, not a global test).

\begin{table}[!htbp]
\centering
\caption{Disorder statistics for $L=64$, $W/t=1$, and 512 realizations per correlation length. Uncertainties are one standard error across realizations. The exact ensemble mean square is unity.}
\label{tab:disorder_validation}
\begin{tabular}{cccc}
\toprule
$\xi/a$ & $\widehat K_L(0)$ & $\widehat K_L(1)$ & $c_L(1)$\\
\midrule
0   & $1.0002\pm0.0010$ & $-0.00002\pm0.00048$ & 0\\
0.5 & $1.0002\pm0.0010$ & $0.13544\pm0.00054$ & 0.13534\\
1   & $1.0008\pm0.0017$ & $0.60733\pm0.00140$ & 0.60653\\
2   & $1.0005\pm0.0035$ & $0.88258\pm0.00331$ & 0.88250\\
4   & $0.9949\pm0.0069$ & $0.96414\pm0.00683$ & 0.96923\\
\bottomrule
\end{tabular}
\end{table}

The high-momentum power fraction $L^{-2}\sum_{|\bm q|a\geq\pi/2}\mathcal F[K](\bm q)$ decreases on $L=64$ from measured $0.8062$ at $\xi=0$ to $0.2956$, $0.007656$, and $3.36\times10^{-9}$ at $\xi/a=1,2,4$, respectively. This validates spectral redistribution, not electronic scattering rates. With $\bar V=L^{-2}\sum_{\bm n}V(\bm n)$, the exact uniform-mode power is
\begin{equation}
 f_0=\frac{\langle\bar V^2\rangle}{W^2}
 =\frac{\mathcal F[K](\bm 0)}{L^2}=\left[\frac{1}{L}\sum_{n=0}^{L-1}c_L(n)\right]^2.
 \label{eq:uniform_power}
\end{equation}
At $\xi/a=4$, measured $f_0=0.6666,0.1744,0.0220$ for $L=12,24,64$ (exact $0.6681,0.1745,0.0245$). The nonuniform variance is $W^2(1-f_0)$. Uniform shifts cannot alter the fixed-filling eigenprojector, but can alter band alignment at fixed energy. This finite-size effect is important for interpreting the electronic calculations.

\FloatBarrier
\subsection{Finite-size Bott-index survey (Simulation 5)}
\label{sec:bott_survey}
We sample both reference masses, $L=12,16$, $\xi/a=0,1,2,4$ and $W/t=0.5,1,1.5,2,3,4$, with 24 independent white-noise fields per size paired across masses, strengths and correlations (seed sequence initialized with 20261223, size and realization index). The 2304 disordered Hamiltonians use 48 independent base fields; $W=0$ is deterministic. Acceptance requires minimum projected singular value $s_{\min}>10^{-8}$, minimum commutator branch margin $b_{\min}>10^{-7}$ rad, integer and modulus residuals below $10^{-6}$, and $\delta/t>10^{-10}$. Sensitivity warnings flag $s_{\min}<0.05$ or $b_{\min}<0.05$ rad without excluding primary results.

Clean torus spectra at $m/t=-3,-2.2,-1,1,3$ match discrete Bloch spectra within $4.35\times10^{-14}t$, and Bott indices reproduce their Chern numbers. An onsite shift of $0.37t$ leaves $B$ and $\delta$ unchanged. All disordered cases pass acceptance: 1337 have $B=0$ and 967 have $B=+1$ (pooled counts are not phase probabilities). The maximum integer residual is $8.44\times10^{-15}$; minimum $s_{\min}=0.00944$ and $b_{\min}=0.00181$ rad; 70 cases trigger sensitivity warnings.

\begin{figure}[!htbp]
\centering
\includegraphics[width=0.86\textwidth]{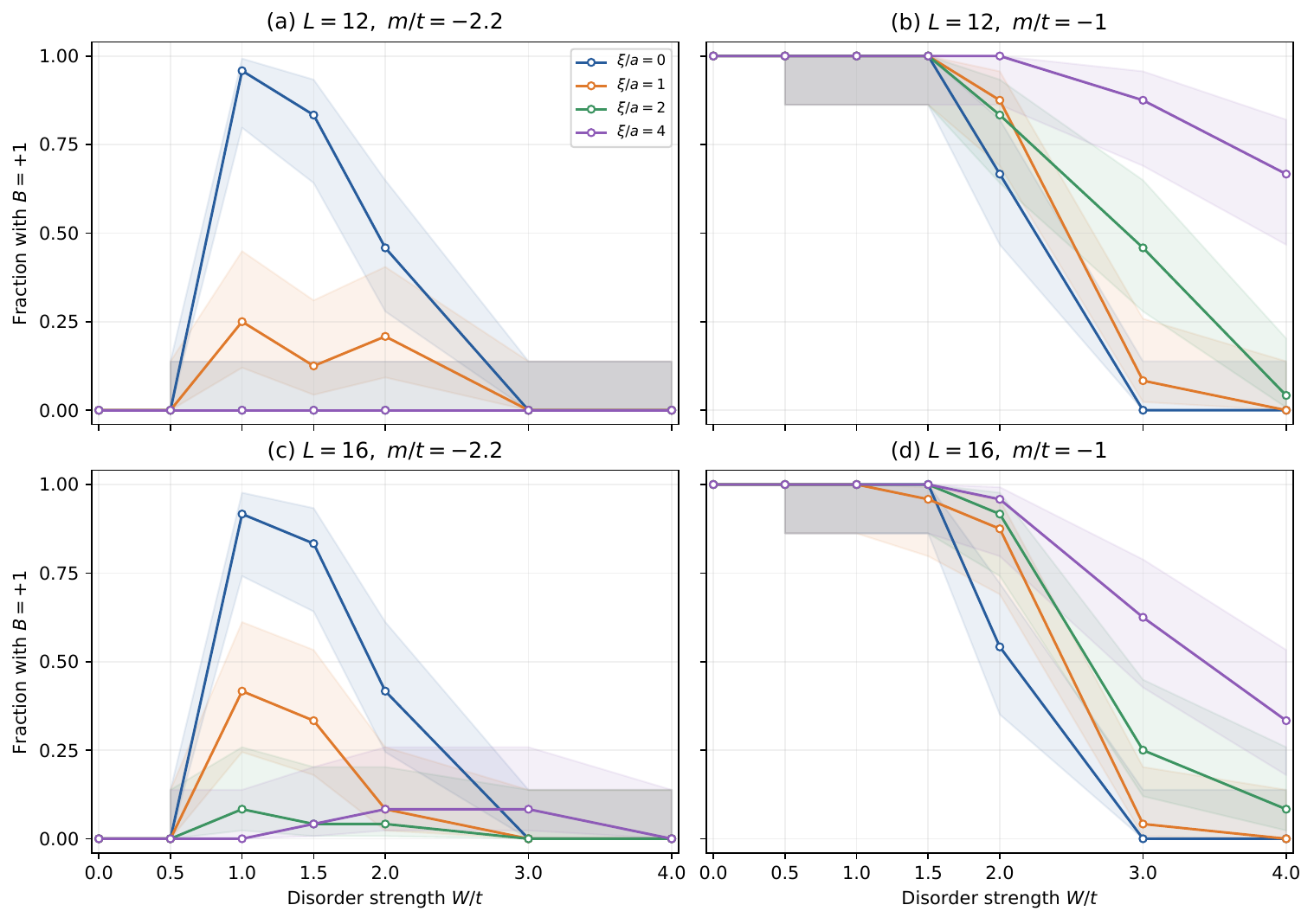}
\caption{Fraction with $B=+1$ on $L=12,16$ tori. Disordered points use 24 realizations; shading connects pointwise 95\% Wilson intervals, not simultaneous or paired-difference intervals. $W=0$ is deterministic.}
\label{fig:bott_diagram}
\end{figure}

For the initially trivial mass, Fig.~\ref{fig:bott_diagram} and Table~\ref{tab:bott_counts} show suppression of disorder-induced nontrivial indices at longer correlation lengths. At $L=16$, $W/t=1$, counts fall from $22/24$ (91.7\%, Wilson interval 74.2--97.7\%) at $\xi=0$ to $10/24$, $2/24$, $0/24$ at $\xi/a=1,2,4$. The zero count has an upper Wilson bound of 13.8\%. The paired change from $\xi=0$ to $2a$ has 20 losses and no gains ($L=12$: 23 losses, no gains).

For the initially topological mass at $W/t=3$, no uncorrelated configuration retains $B=+1$, but $21/24$ and $15/24$ retain it at $\xi/a=4$ for $L=12,16$, respectively. The latter has Wilson interval 42.7--78.8\% and 15 paired gains without losses. Excluding sensitivity warnings changes $15/24$ to $14/22$; the initially trivial $L=16$, $W/t=1$, $\xi/a=2$ case changes from $2/24$ to $1/21$. The qualitative contrast survives these exploratory checks.
\begin{table}[!htbp]
\centering
\caption{Selected counts of $B=+1$ out of 24 realizations per parameter point. Illustrative points are selected from the completed survey to show contrasting behavior of the two reference masses, not as an independent confirmatory test.}
\label{tab:bott_counts}
\begin{tabular}{cccrrrr}
\toprule
$L$ & $m/t$ & $W/t$ & \multicolumn{4}{c}{$\xi/a$}\\
\cmidrule(lr){4-7}
 & & & 0 & 1 & 2 & 4\\
\midrule
12 & -2.2 & 1 & 23 & 6 & 0 & 0\\
12 & -1 & 2 & 16 & 21 & 20 & 24\\
12 & -1 & 3 & 0 & 2 & 11 & 21\\
16 & -2.2 & 1 & 22 & 10 & 2 & 0\\
16 & -1 & 2 & 13 & 21 & 22 & 23\\
16 & -1 & 3 & 0 & 1 & 6 & 15\\
\bottomrule
\end{tabular}
\end{table}

\begin{figure}[!htbp]
\centering
\includegraphics[width=0.85\textwidth]{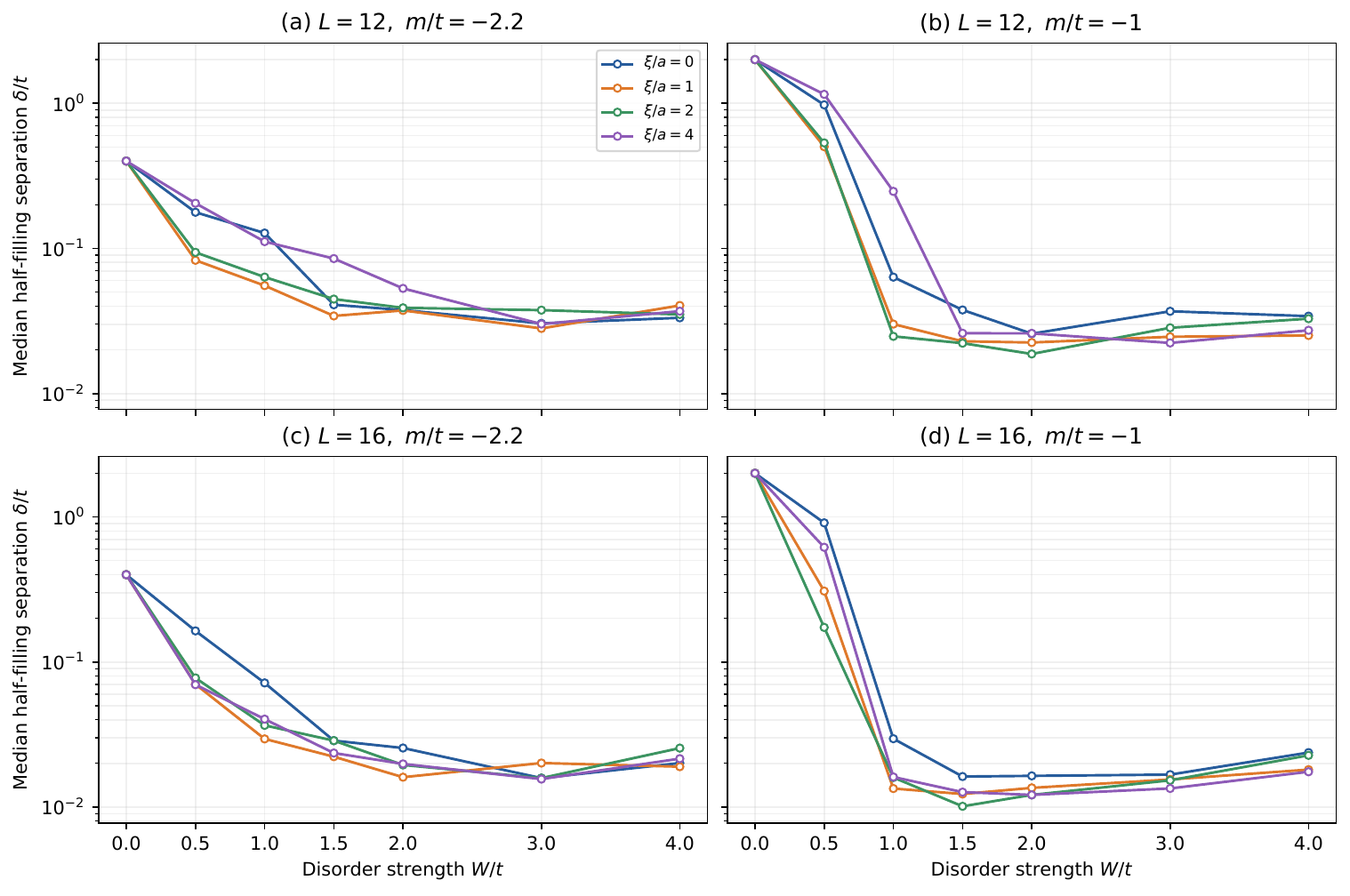}
\caption{Median half-filling level separation for the same ensemble as Fig.~\ref{fig:bott_diagram}. The logarithmic axis highlights the substantial decrease with disorder.}
\label{fig:bott_gap}
\end{figure}

At $\xi/a=4$, exact uniform-mode fractions are $0.6681$ and $0.3922$ for $L=12,16$; at $\xi/a=2$ they are $0.1745$ and $0.0982$. Thus, retention at fixed nominal $W$ may partly reflect reduced nonuniform RMS. Larger sizes and comparisons matched at $W\sqrt{1-f_0}$ are needed. The median half-filling separation falls strongly with disorder (Fig.~\ref{fig:bott_gap}); at $L=16$, $m/t=-1$, $W/t=2$, $\xi/a=2$, it is $0.0121t$ despite $22/24$ nontrivial indices. Finite-level separation is neither a thermodynamic gap nor a mobility gap.

\FloatBarrier
\subsection{Two-terminal conductance (Simulation 6)}
\label{sec:transport}
The open geometries are $N_x\times N_y=24\times12$ and $40\times20$, with the same mass, disorder-strength and correlation-length grid as Simulation 5 and 64 independent base noise inputs per geometry paired across parameters (6144 disordered devices). Transport uses the fixed-energy contacts of Sec.~\ref{sec:transport_method}, whereas the Bott calculation fixes filling; the two ensembles are not sample matched.

A 1601-momentum lead calculation confirms one propagating mode per direction at $E/t=-0.15$, $0.1$, and $0.15$. At $E_F/t=0.1$, the clean $m/t=-1$ devices yield $g=0.99999952$ and $0.99999920$ for the two sizes; the clean trivial barriers yield $1.8893\times10^{-4}$ and $2.5235\times10^{-6}$. For 512 open disorder fields per geometry and correlation length the maximum standardized validation residual is 2.52. Eight dense-inversion checks agree within $5.6\times10^{-15}$; the maximum surface Dyson residual is $8.9\times10^{-14}$ at $\eta/t=10^{-8}$. Reducing $\eta/t$ to $10^{-9}$ changes $g$ by at most $1.87\times10^{-4}$ and does not change threshold membership at $g=0.9$. The maximum directional transmission difference and leading-mode flux deficit at the larger regulator are $1.52\times10^{-4}$ and $3.71\times10^{-4}$, respectively. Directional equality tests flux conservation, not time-reversal symmetry; these bounds do not establish relative precision for exponentially small transmissions.

\begin{figure}[!htbp]
\centering
\includegraphics[width=0.85\textwidth]{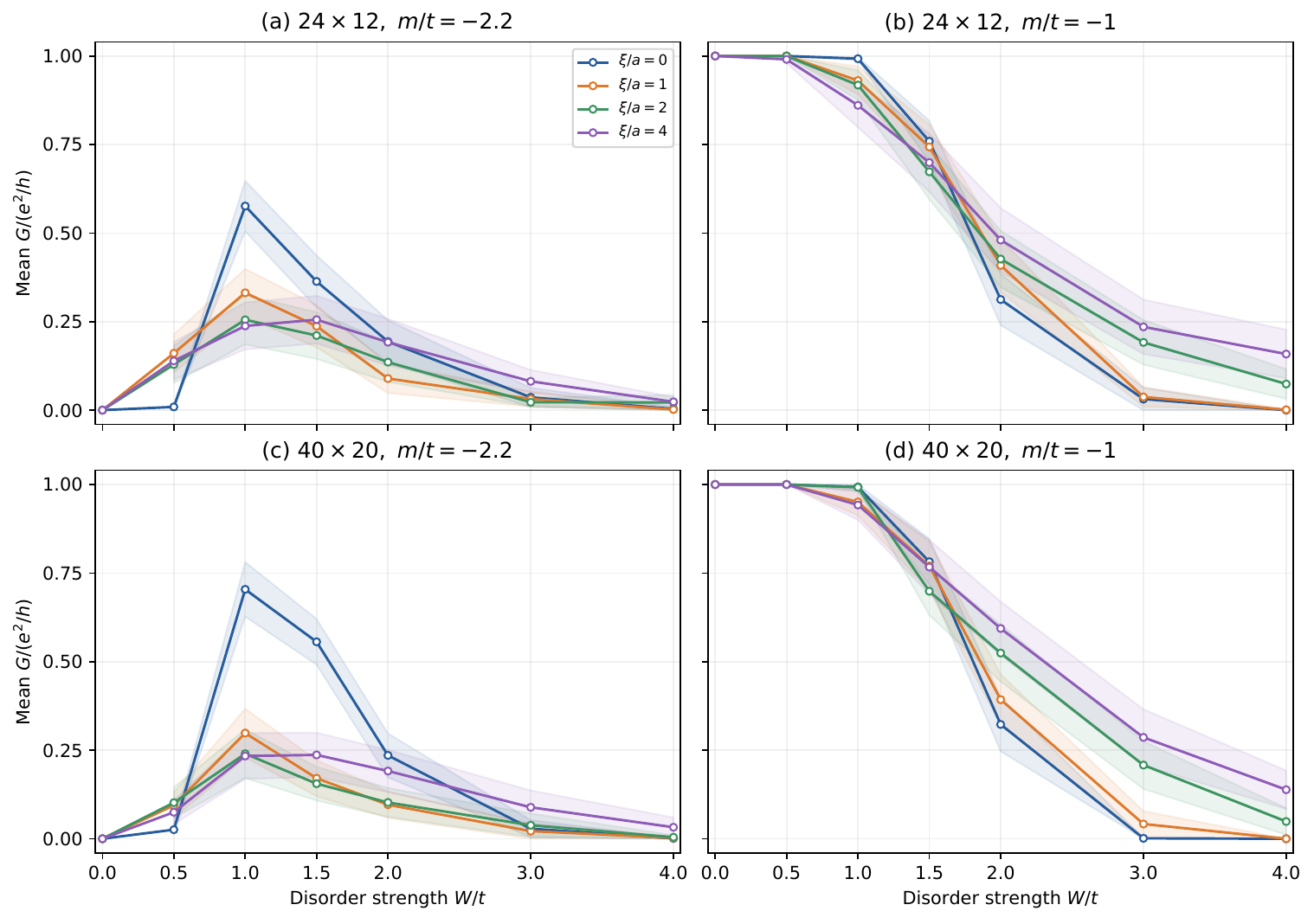}
\caption{Mean $g=G/(e^2/h)$ at $E_F/t=0.1$ in the two open geometries (64 realizations per disordered point). Shading: mean $\pm2$ estimated standard errors, clipped to $[0,1]$; clean points are deterministic.}
\label{fig:transport_mean}
\end{figure}
\begin{figure}[!htbp]
\centering
\includegraphics[width=0.85\textwidth]{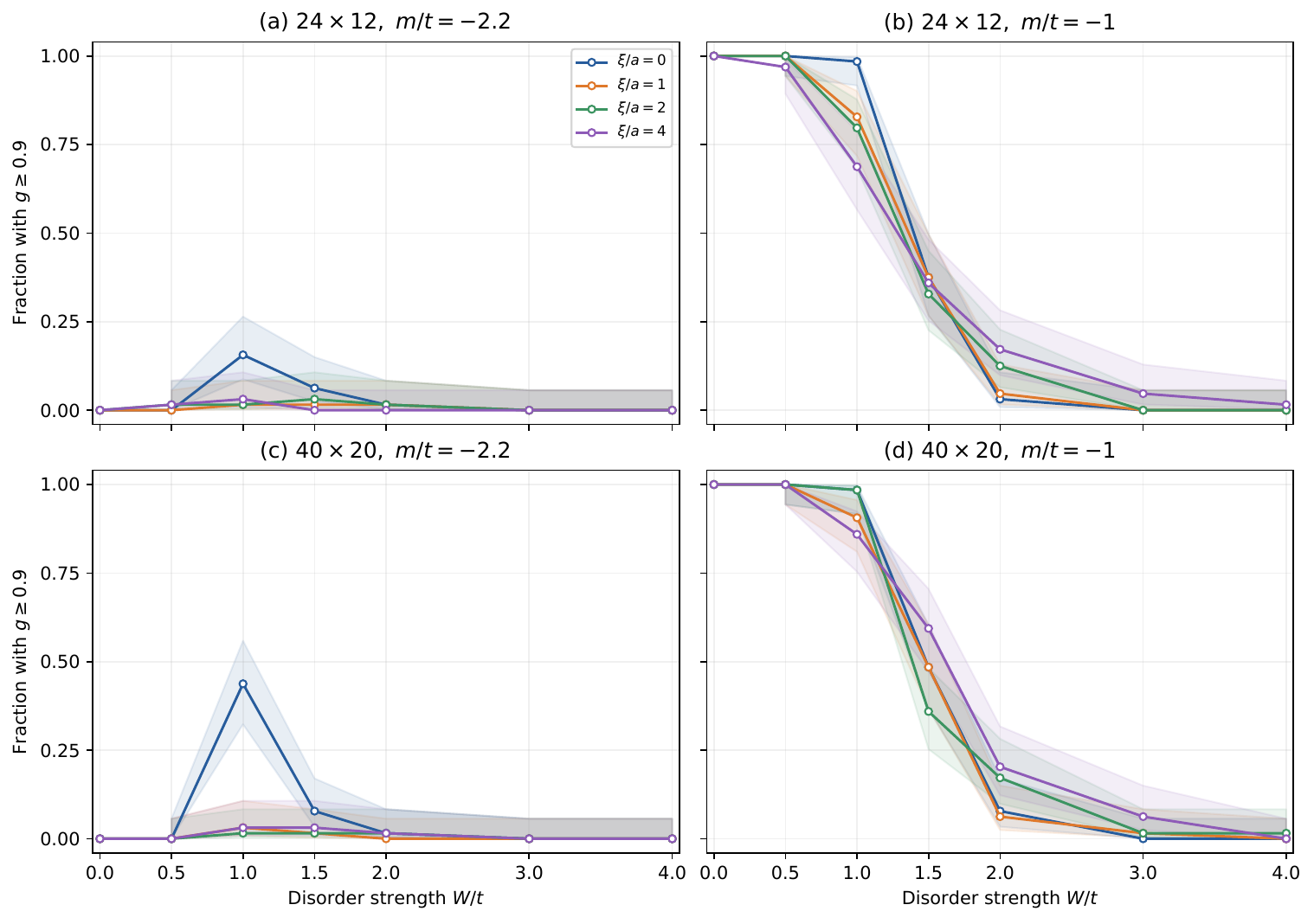}
\caption{Fraction of the same devices with $g\geq0.9$. Shading connects pointwise 95\% Wilson intervals. The threshold describes transmission, not topological phase probability.}
\label{fig:transport_high}
\end{figure}

Figures~\ref{fig:transport_mean}--\ref{fig:transport_high} and Table~\ref{tab:transport} show that uncorrelated disorder enhances transmission near $m/t=-2.2$, $W/t=1$, but longer correlations suppress that enhancement. In the larger geometry, increasing $\xi/a$ from 0 to 4 lowers the mean $g$ from $0.704$ to $0.234$ (paired change $-0.470\pm0.051$, one standard error), the median from $0.860$ to $0.143$, and high-transmission counts from 28 to 2. At $m/t=-1$, all 64 larger devices for each $\xi$ at $W/t=0.5$ satisfy $g\geq0.9$. Increased correlations enhance mean transport at representative stronger-disorder points (not uniformly monotonically). At $W/t=2$, endpoint means increase from $0.312$ to $0.480$ and $0.323$ to $0.594$ in the two sizes. At $W/t=3$ the larger device has paired mean increase $0.285\pm0.040$ and median increase from $8.7\times10^{-7}$ to $0.176$, but only 4 of 64 correlated samples at $\xi=4a$ satisfy $g\geq0.9$. Enhanced conductance is not a quantized plateau.
\begin{table}[htbp]
 \centering
 \small
 \setlength{\tabcolsep}{4.5pt}
 \caption{Selected two-terminal transport results for both device geometries at $E_F/t=0.1$. Values are mean $g\pm$ one standard error; parentheses give the number of configurations with $g\geq0.9$ out of 64.}
 \label{tab:transport}
 \begin{tabular}{rrcccc}
 \toprule
 $m/t$ & $W/t$ & $\xi/a=0$ & $\xi/a=1$ & $\xi/a=2$ & $\xi/a=4$ \\
 \midrule
 \multicolumn{6}{l}{\textbf{$N_x\times N_y=24\times12$}} \\
 $-2.2$ & 1 & $0.576\pm0.036$ & $0.332\pm0.034$ & $0.255\pm0.035$ & $0.238\pm0.033$ \\
 & & (10) & (1) & (1) & (2) \\
 $-1$ & 2 & $0.312\pm0.036$ & $0.409\pm0.038$ & $0.427\pm0.040$ & $0.480\pm0.045$ \\
 & & (2) & (3) & (8) & (11) \\
 $-1$ & 3 & $0.031\pm0.016$ & $0.038\pm0.014$ & $0.191\pm0.032$ & $0.235\pm0.038$ \\
 & & (0) & (0) & (0) & (3) \\
 \midrule
 \multicolumn{6}{l}{\textbf{$N_x\times N_y=40\times20$}} \\
 $-2.2$ & 1 & $0.704\pm0.039$ & $0.298\pm0.034$ & $0.240\pm0.034$ & $0.234\pm0.032$ \\
 & & (28) & (2) & (1) & (2) \\
 $-1$ & 2 & $0.323\pm0.038$ & $0.393\pm0.036$ & $0.524\pm0.040$ & $0.594\pm0.038$ \\
 & & (5) & (4) & (11) & (13) \\
 $-1$ & 3 & $0.0012\pm0.0006$ & $0.042\pm0.018$ & $0.208\pm0.034$ & $0.286\pm0.040$ \\
 & & (0) & (1) & (1) & (4) \\
 \bottomrule
 \end{tabular}
\end{table}

\FloatBarrier
\subsection{Spatial current distribution (Simulation 7)}
\label{sec:spatial_current}
We apply Eqs.~\eqref{eq:bond_current}--\eqref{eq:edge_concentration} to the same 6144 transport realizations, not an additional independent ensemble. Clean topological devices give $f_{e,2}\simeq1$ and nearly unit $g$, whereas clean trivial barriers do not qualify for the $g\geq0.1$ subset. Eight dense-matrix checks agree in $g$ within $1.51\times10^{-14}$ and in individual bond fluxes within $1.16\times10^{-13}$. Across the entire ensemble, $g$ agrees with saved transport results within $3.28\times10^{-12}$. Maximum site-continuity and absorption-corrected cut residuals are $1.31\times10^{-11}$ and $7.72\times10^{-12}$. At $\eta/t=10^{-9}$, the maximum qualifying concentration change is $8.35\times10^{-6}$, with unchanged qualifying membership. Maximum individual bond-flux change is $0.0496$, so small local fluxes need not be relatively precise; displayed maps change by less than $9.8\times10^{-6}$ of their respective peak absolute bond fluxes.

\begin{figure}[!htbp]
\centering
\includegraphics[width=\textwidth]{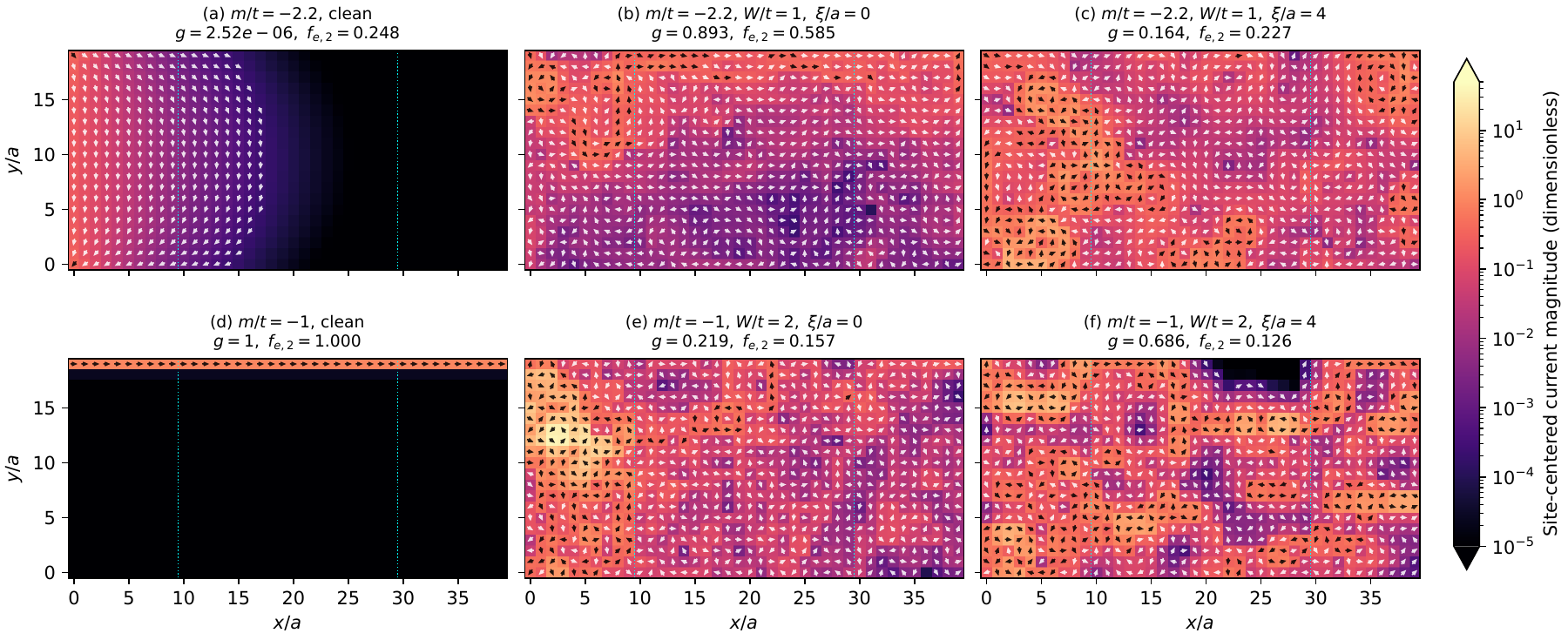}
\caption{Left-injected currents at $E_F/t=0.1$ for $40\times20$ devices. Colors show site-centered magnitude (common logarithmic scale); fixed-length arrows indicate direction, omitted below $2\times10^{-4}$. Dotted lines bound the central region. Disordered panels use matched realization indices. Titles report $g$ and $f_{e,2}$.}
\label{fig:spatial_maps}
\end{figure}

Figure~\ref{fig:spatial_maps} illustrates paired $40\times20$ maps. For each mass and nonzero $W$, the base-field index minimizes summed squared distances from the two marginal median conductances at $\xi/a=0,4$ (zero-based index 9 at $m/t=-2.2$, $W/t=1$; 38 at $m/t=-1$, $W/t=2$). The clean trivial map shows current decay, unlike the clean topological upper-edge channel. In the initially trivial pair, increasing correlation length lowers $g$ from $0.893$ to $0.164$ and $f_{e,2}$ from $0.585$ to $0.227$. In the initially topological pair, $g$ increases from $0.219$ to $0.686$ while $f_{e,2}$ decreases from $0.157$ to $0.126$. These are representative examples, not ensemble averages.

\begin{figure}[!htbp]
\centering
\includegraphics[width=0.85\textwidth]{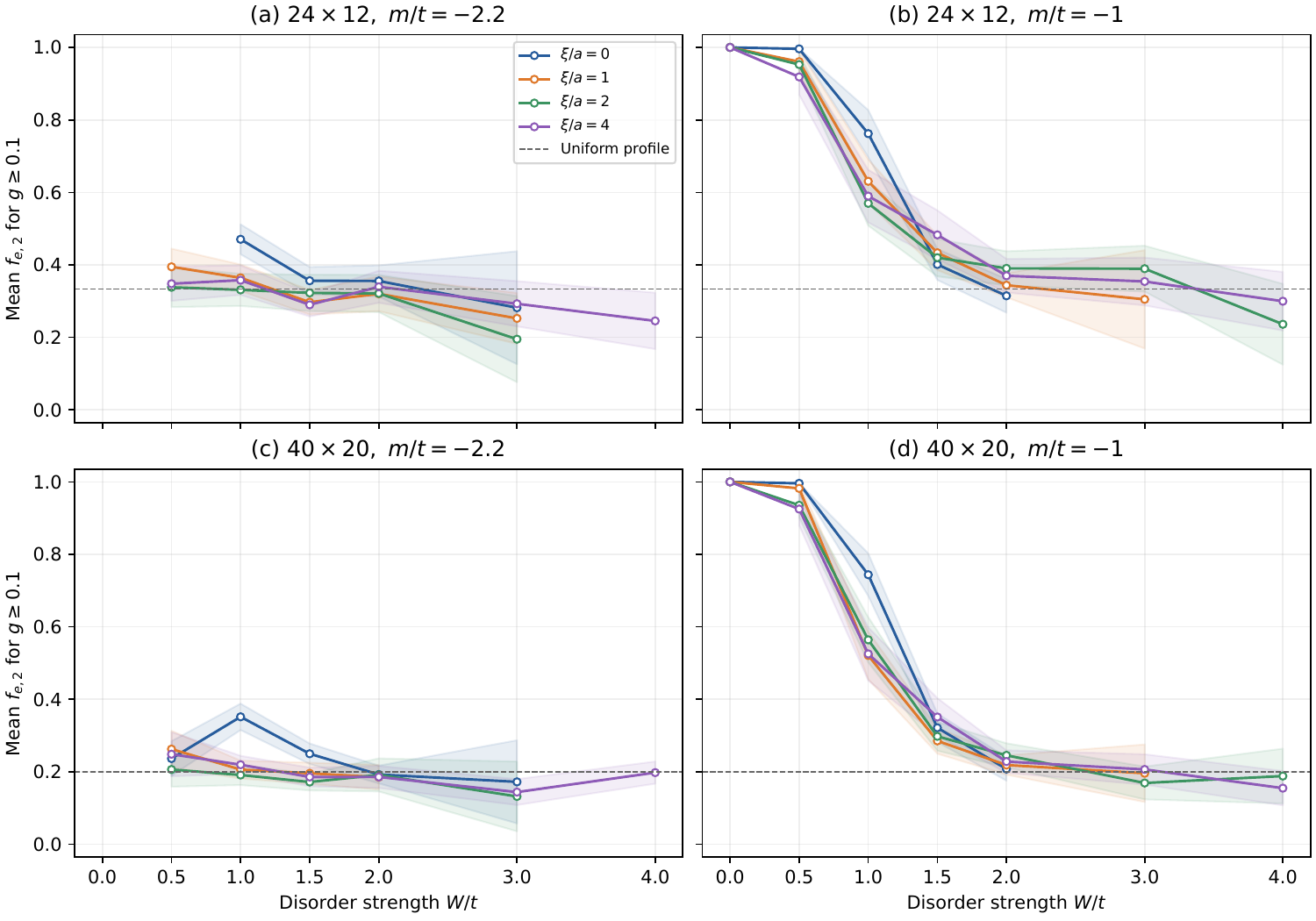}
\caption{Conditional mean $f_{e,2}$ for $g\geq0.1$; disordered points with fewer than five qualifying realizations are omitted. Shading: mean $\pm2$ estimated standard errors clipped to $[0,1]$. Dashed lines: uniform reference $4/N_y$.}
\label{fig:edge_concentration}
\end{figure}

The ensemble concentrations (Fig.~\ref{fig:edge_concentration}) are near unity in the clean topological case but fall under disorder. For $40\times20$ devices with $m/t=-1$, $\xi=0$, the conditional concentration is $0.996$ at $W/t=0.5$ and $0.744$ at $W/t=1$, despite mean $g=0.993$ at the latter point. For both masses, the stronger-disorder profiles approach the geometric reference $4/N_y$.

\begin{table}[htbp]
 \centering
 \small
 \setlength{\tabcolsep}{5pt}
 \caption{Selected conditional mean boundary concentrations in the $40\times20$ device ($g\geq0.1$). Values are $\langle f_{e,2}\rangle\pm$ one standard error, with the qualifying count out of 64 in parentheses. A dash denotes an empty qualifying subset.}
 \label{tab:current_concentration}
 \begin{tabular}{rrcccc}
 \toprule
 $m/t$ & $W/t$ & $\xi/a=0$ & $\xi/a=1$ & $\xi/a=2$ & $\xi/a=4$ \\
 \midrule
 $-2.2$ & 1 & $0.352\pm0.018$ & $0.206\pm0.012$ & $0.191\pm0.014$ & $0.220\pm0.012$ \\
 & & (59) & (42) & (34) & (35) \\
 $-1$ & 2 & $0.208\pm0.016$ & $0.219\pm0.013$ & $0.246\pm0.017$ & $0.228\pm0.016$ \\
 & & (45) & (54) & (56) & (59) \\
 $-1$ & 3 & --- & $0.196\pm0.040$ & $0.169\pm0.023$ & $0.207\pm0.021$ \\
 & & (0) & (7) & (26) & (35) \\
 \bottomrule
 \end{tabular}
\end{table}

In the larger initially trivial device at $W/t=1$, the endpoint mean concentrations decrease from $0.352$ to $0.220$ (59 and 35 qualifying cases; Table~\ref{tab:current_concentration}). The 31 jointly qualifying pairs give a mean change $-0.130\pm0.032$. By contrast, at $m/t=-1$, $W/t=2$, increasing $\xi/a$ from zero to four enhances mean conductance from $0.323$ to $0.594$ while conditional concentration changes from $0.208$ to $0.228$, near the geometric reference $0.2$. The 42 jointly qualifying pairs give concentration change $0.016\pm0.025$ and mean conductance increase $0.170$. Conditional backflow fractions $0.445$ and $0.429$ at the endpoints indicate substantial counterflow. At $W/t=3$, $\xi/a=4$ gives conditional concentration $0.207$; no uncorrelated configurations qualify.

\begin{figure}[!htbp]
\centering
\includegraphics[width=\textwidth]{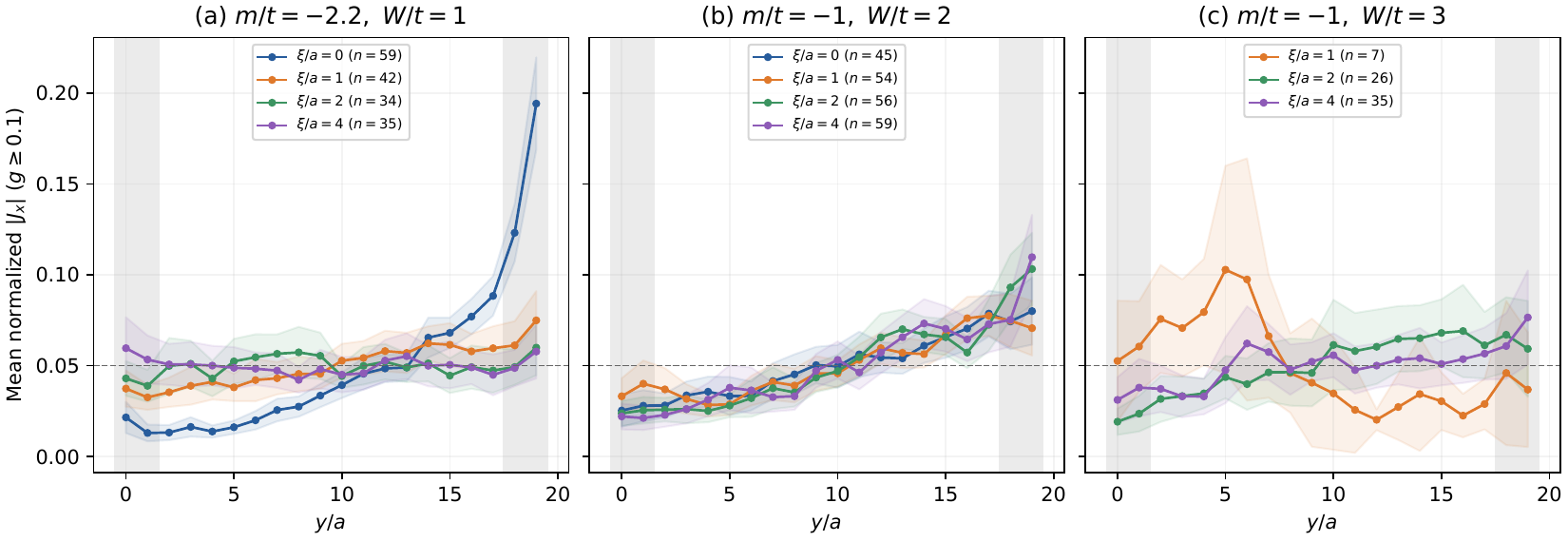}
\caption{Mean normalized absolute longitudinal current $p_y$ in selected $40\times20$ devices, conditional on $g\geq0.1$. Legends give qualifying counts; $n<5$ is omitted. Shading is mean $\pm2$ estimated standard errors; gray strips mark edge rows and dashed lines $1/N_y$.}
\label{fig:transverse_current}
\end{figure}

The transverse profiles (Fig.~\ref{fig:transverse_current}) confirm that at the initially trivial mass and $W/t=1$, uncorrelated transmitting samples preferentially concentrate absolute current near the upper boundary, whereas correlated profiles are flatter. At the initially topological mass and stronger disorder the profiles span much of the width. These magnitude-based injection diagnostics distinguish enhanced transmission from restored clean-edge confinement, but cannot decompose net transmitted charge into edge and bulk components.

\FloatBarrier
\section{Discussion}
Spatial correlations modify the distribution of momentum transfer at fixed local ensemble variance. In a weak-disorder approximation the lattice self-energy is
\begin{equation}
 \Sigma(\bm k,E)\simeq N^{-1}\sum_{\bm q}S_{\rm lat}(\bm q)[E+i0^+-H_0(\bm k-\bm q)]^{-1},
\end{equation}
where $S_{\rm lat}$ is the discrete covariance spectrum. Its $\sigma_z$ component can renormalize an effective Dirac mass \cite{grothtai}; smooth potentials may instead create spatially varying local chemical potentials. These are possible mechanisms, not established by the finite-system surveys. The suppression of nontrivial Bott indices near the trivial reference mass is qualitatively consistent with prior correlated-disorder studies \cite{girschik}. At the topological reference mass, enhanced strong-disorder transmission coexists with broad absolute-current profiles and local counterflow rather than restoration of clean edge confinement. A broad profile cannot rule out a net boundary component.

Three limitations are central. First, the uniform disorder mode on small tori reduces nonuniform RMS at long correlation length, inducing finite-size dependence. Second, fixed-filling Bott indices and fixed-energy conductance differ in ensemble, boundary conditions and energy alignment; their qualitative agreement is not proof of a bulk phase. Third, two sizes (with both length and width varying for transport) cannot establish a localization-length scaling law or critical exponent. Larger tori at fixed finite $\xi$, matched nonuniform RMS, fixed-energy topology and localization tests are needed. Local Chern markers \cite{bianco}, inverse participation ratios and transfer-matrix localization-length ratios across multiple widths would complement these diagnostics. Energy sweeps, independent transport implementations and paired resampling would strengthen uncertainty estimates. A comparison with the Haldane model \cite{haldane} at matched clean gap and disorder statistics is also natural but has not been performed. The model excludes interactions, spin, inelastic scattering and material-specific parameters.

\section{Conclusion}
Clean-spectrum, Chern-number, edge-state and disorder-generation benchmarks validate the numerical framework. Finite-size simulations reveal opposite trends: correlations suppress disorder-induced nontrivial configurations and enhanced transmission near the initially trivial mass, but can favor nontrivial-index retention and enhanced transmission near the initially topological mass. Crucially, at $m/t=-1$, $W/t=2$ the enhanced mean conductance at longer correlation length is not accompanied by recovery of the strongly boundary-confined clean current profile. Finite-size uniform-mode effects, fixed-filling versus fixed-energy differences, and the magnitude-based current diagnostic constrain the interpretation. Neither a thermodynamic phase boundary nor a mobility gap, critical exponent or microscopic transport mechanism is established.

\end{document}